\documentclass[aip,jcp,reprint,noshowkeys,superscriptaddress,floatffix]{revtex4-2}

\usepackage[utf8]{inputenc}
\usepackage[T1]{fontenc}
\usepackage[english]{babel}
\usepackage[dvipsnames]{xcolor}

\usepackage{amsmath,amssymb,amsfonts,mathtools}
\usepackage{bm} % amsmath recommend to use this package for a robust version of math bold font
\usepackage{mleftright} % Nicer delimiters than \left and \right

\usepackage{physics} % Many macros useful to write physics
\usepackage{siunitx} % SI notations for physical unit
\usepackage[version=4]{mhchem} % Chemical notation

\usepackage{graphicx}
\usepackage{capt-of}

\usepackage{tikz}
\usepackage{tikz-feynman}
\usepackage{tikz-feynhand}

\usepackage{hyperref}
\hypersetup{
    colorlinks,
    linkcolor={red!50!black},
    citecolor={red!70!black},
    urlcolor={red!80!black}
  }

\newcommand{\ii}{\mathrm{i}}
\newcolumntype{d}{D{.}{.}{-1}}
\newcommand{\mc}{\multicolumn}
\newcommand{\mcc}[1]{\multicolumn{1}{c}{#1}}
\newcommand{\m}{\phantom{-}}
\newcommand{\z}{\phantom{0}}
\newcommand{\SupInf}{\textcolor{blue}{Supporting Information}}

\begin{document}

\newcommand{\War}{Faculty of Physics, University of Warsaw, 02-093 Warsaw, Poland}
\newcommand{\Micc}{Department of Chemistry, University of Michigan, Ann Arbor, Michigan 48109, USA}
\newcommand{\Micp}{Department of Physics, University of Michigan, Ann Arbor, Michigan 48109, USA}

%--------------------------%
\title{Computational cost reduction strategies for all-electron fully self-consistent $GW$ in molecules and solids}
%--------------------------%

%--------------------------%
\author{Antoine \surname{Marie}}
\email{antoine.marie@fuw.edu.pl}
\affiliation{\War}
% --------------------------%

%--------------------------%
\author{Munkhorgil \surname{Wang}}
% \email{}
\affiliation{\Micc}
%--------------------------%

%--------------------------%
\author{Gaurav \surname{Harsha}}
% \email{}
\affiliation{\Micc}
%--------------------------%

%--------------------------%
\author{Dominika \surname{Zgid}}
% \email{}
\affiliation{\War}
\affiliation{\Micc}
\affiliation{\Micp}

%--------------------------%

%--------------------------%
\begin{abstract}
  The $GW$ approximation of many-body perturbation theory has historically been performed in a one-shot perturbative fashion known as $G_0W_0$.
  However, recent methodological advances in the compact representation of Green's functions, including compact frequency grids and density fitting of two-electron integrals, has brought down the scaling of $GW$ to $\mathcal{O}(K^4)$, allowing a fully self-consistent solution of $GW$ equations for realistic systems.
  While this latter approach has the same formal scaling as $G_0W_0$, the self-consistency inevitably introduces a prefactor proportional to the number of iterations.
  In this work, we investigate three approximations that reduce the computational cost of each single iteration and, therefore, of the overall self-consistency procedure.
  The first two approximations are defined by discarding a set of orbitals, namely core and high-lying virtual orbitals, when computing the dynamic $GW$ self-energy.
  The remaining approximation is known as natural auxiliary functions and corresponds to a truncation of the auxiliary basis set.
  The errors, as well as the computational benefits, introduced by these approximations are systematically assessed first on a set of 34 small molecules and then on 24 medium-sized organic acceptors.
  Subsequently, we analyze periodic solids using a set of 9 simple semiconductors and insulators.
%\bigskip
%\begin{center}
%	\boxed{\includegraphics[width=0.5\linewidth]{TOC}}
%\end{center}
%\bigskip
\end{abstract}
%--------------------------%

\maketitle{}

%=================================================================%
\section{Introduction}
\label{sec:intro}
%=================================================================%

The \textit{ab initio} description of the band structure of materials is of crucial importance in solid state physics and chemistry,~\cite{Mar_2020} as it provides fundamental insights into their electronic properties and enables the prediction and understanding of various physical phenomena, such as metal-insulator transitions,~\cite{ImaFujTok_1998} optical properties,~\cite{OniReiRub_2002} or charge-carrier transport.~\cite{PonLiRei_2020}

The $GW$ approximation can now be considered one of the state-of-the-art methods for band structure calculations in solids,~\cite{Hed_1965,OniReiRub_2002,Rei_2018,GolDvoRin_2019} due to its successful description of band gaps of weakly correlated semiconductors,~\cite{StrMatHan_1980,StrMatHan_1982,HybLou_1985,HybLou_1986,GodSchSha_1987,BlaRubLou_1995} a problem known to be historically challenging for density functional theory.~\cite{AryGun_1998,AulJonWil_2000} 
Based on its success and its relatively low computational cost, the $GW$ approximation was transplanted to quantum chemistry, where it is also now widely used to compute ionization potentials (IPs) and electron affinities (EAs) of molecules.~\cite{GroRohMit_2001,RosJacThy_2010,Ke_2011,BlaAttOle_2011,KorMar_2012,ShaTamDoa_2012,Bru_2012,VanWeiEve_2013,KovFoeSan_2014}

The $GW$ method has historically been performed mainly in a one-shot perturbative fashion known as $G_0W_0$,~\cite{StrMatHan_1980,HybLou_1985,GodSchSha_1988,VonHor_1988,NorHybLou_1991,BlaZhuLou_1994,RohKruPol_1995} or with some partial self-consistency.~\cite{HybLou_1986,FalVanKot_2004,VanKotFal_2006,KotVanFal_2007,ShiKre_2007,BlaAttOle_2011,MarCarRen_2012,KapHarSei_2016,WilDelHut_2016}
These variants are approximate and the $GW$ method should, in principle, be performed fully self-consistently.
This ``exact'' flavor of $GW$ is usually referred to as self-consistent $GW$ (sc$GW$).~\cite{SchEgu_1998,StaDahVan_2009,KutHauSav_2012,CarRinRen_2013,KovFoeSan_2014,Kut_2017,LanSheLi_2017,GruLiuKal_2018,IskYehGul_2020,YehIskZgi_2022}
The full self-consistency is attractive as it is thermodynamically consistent, conservation-laws preserving and free from the starting-point dependency.
While there has been a few early investigations of sc$GW$, it has not found widespread use because of its large computational cost.
Recent progress in the compact representation of imaginary-time and Matsubara frequency Green's functions~\cite{ShiOtsOhz_2017,ChiYosOts_2019,LiWalChi_2020} has enabled a much more systematic development and use of sc$GW$ calculations for both molecules and solids.~\cite{YehIskZgi_2022,WenAbrHar_2024,HarAbrWen_2024}
Note that these advances also benefited $G_0W_0$, and, due to its self-consistent nature, sc$GW$ remains intrinsically more expensive than $G_0W_0$.

For molecular and periodic systems, within the density fitting approximation for two-electron integrals, the scaling of the $GW$ approximation  is $\mathcal{O}(N_{Q}^2N_{AO}^{2})$ and  $\mathcal{O}(N_{\vb{k}}^2N_{Q}^2N_{AO}^{2})$, respectively, where $N_{\vb{k}}, N_{Q}$ and $N_{\text{AO}}$ are the number of $\vb{k}$-points, the number of auxiliary functions and the number of atomic orbitals (AOs).
Ideally, $N_{\vb{k}}$ should be increased in order to reach the thermodynamic limit, or at least should be large enough such that one can extrapolate with respect to $N_{\vb{k}}$.
The associated computational cost can be reduced by considering only irreducible $\vb{k}$-points, \textit{i.e.} by accounting for the symmetry of the solids.~\cite{DonGul_2025,HarJazMar_2026}

The second factor $N_{Q}$ determining the scaling is the size of the underlying auxiliary basis set.
Kállay and co-workers have shown that after a transformation to a natural auxiliary functions (NAF) basis set, $N_{Q}$ can be significantly truncated without deteriorating the accuracy of  calculations relying on density fitting.~\cite{Kal_2014}
This strategy has since been successfully used in quantum chemistry methods such as coupled-cluster (CC) and the algebraic diagrammatic construction (ADC).~\cite{MesNagKal_2017,MesNagKal_2018,MesKal_2023,MukJanDut_2023,MajMukMan_2026,MukMajDut_2026} 
Recently, T\"{o}lle and co-workers have applied it to accelerate $G_0W_0$ calculations and benchmarked the associated error for IPs of molecules,~\cite{TolNieNeu_2024} while in Ref.~\citenum{BacAllSco_2025} it has been applied within a zero-temperature sc$GW$ algorithm.
The NAF approximation was extended to periodic systems for the first time in Ref.~\citenum{CheSerSok_2026} where it was applied to periodic ADC.

The third factor $N_{\text{AO}}$ determining the scaling depends on the size of the one-electron basis set, which in principle should be increased towards the complete basis set limit.
By analogy with the NAF strategy, it is desirable to truncate $N_{\text{AO}}$ to lower the prefactor of the orbital scaling of sc$GW$ within a given basis set.
There are two complementary ways to perform this truncation: freezing energetically deep core orbitals or high-energy virtual orbitals.
These will be referred to as frozen core (FC) and frozen virtual orbitals (FVO) approximations, respectively. 

Throughout this manuscript, the FC approximation refers to an all-electron sc$GW$ calculation where the dynamic part of the self-energy is computed only in the valence space.
The FC error of the $G_0W_0$ method has been assessed for IPs and EAs of molecular systems in Refs.~\citenum{TolNieNeu_2024} and \citenum{BruMar_2013} where it was shown to be of the order of \SI{0.01}{eV}.
In Ref.~\citenum{RosJacThy_2010}, the authors have shown that within sc$GW$ for molecules the core-valence static correlation could definitely not be neglected.
However, the error associated with core-valence dynamic correlation remains unclear.

The FC approximation is not as common for periodic systems as it is for molecular systems because calculations for solids are usually performed with pseudo-potentials.
While using pseudo-potentials greatly reduces the cost of calculations, performing all-electron $GW$ calculations is still desirable for systematic inclusion of relativistic effects, studying core ionization, or simply removing the pseudo-potential transferability error (which has been nicely illustrated at the $GW$ level in Ref.~\citenum{GomLiSch_2008}).
In cases where this pseudo-potential error is too large and where adding more orbitals to the valence space is computationally unaffordable, a core-polarization potential can be used to account for missing static and dynamic core-valence correlation.\cite{ShiZhuLou_1992,ShiZhuLou_1997}
Note that similar methods could, in principle, also be used in all-electron FC calculations.

The complementary FVO strategy corresponds to not taking into account the highest-lying virtual orbitals in the calculation of the dynamic self-energy.~\cite{SosGeeTru_1989}
While this is a very crude approximation in the canonical molecular orbital (MO) basis, in a judiciously chosen basis (usually natural orbitals (NOs)\cite{Low_1955} obtained with lower-level methods) a moderate to large number of orbitals, ranging from 20\% up to 50\% depending on the system and the basis set, can be discarded without any significant error.
This cost-reduction strategy has been widely employed for correlated calculations in quantum chemistry, in particular with MP2 NOs.~\cite{TauBar_2005,AquTodGag_2009,LanKhiDol_2010,SegGarAqu_2015,KumCra_2017,MesNagKal_2017,MesNagKal_2018,RamSukSch_2019,PokIzmKry_2020,LanBer_2020,GyeKalNag_2021,MesKal_2023,MukJanDut_2023,LiMaoHua_2024,MajMukMan_2026,MukMajDut_2026}
Although less common than for molecules, the FVO approximation has also been applied in solids.~\cite{GruBooMar_2011,Gru_2015,RamSukSch_2019,LanBer_2020,LauYuZhu_2022,NeuYeBer_2022,NeuBer_2023}
In addition, many related ideas based on local natural orbitals or domain-based local pair natural orbitals have been implemented.~\cite{PisMasCas_2008,UsvCivMas_2011,YeBer_2024,YeBer_2024a,YeBer_2024b,NejZhuSor_2025,ZhuNejKom_2025,ZhuKomNej_2026}

The strategies based on the elimination of NOs have been scarcely used in the $GW$ framework because $GW$ is already considered a relatively low-cost technique.
Still, Monzel and co-workers have shown that direct MP2 NOs (MP2 without the second-order exchange term) can be used to lower the cost of one-shot $G_0W_0$ calculations without altering the accuracy of the predicted principal IPs.~\cite{MonHolKlo_2023}

In this work, we will consider various cost reduction strategies, namely the FC, NAF and FVO approximations, for the finite-temperature sc$GW$ method executed on the imaginary axis.
As mentioned previously, the NAF and FC approximations can also be beneficial for $G_0W_0$, \textit{i.e.} the first iteration of sc$GW$ calculations.
On the other hand, the FVO approximation for sc$GW$ relies on an untruncated $G_0W_0$ calculation as a lower level theory to determine the NO basis.
These three approximations will be benchmarked for IPs and EAs of molecules as well as band gaps of simple semiconductors and insulators.

This manuscript is organized as follows.
The sc$GW$ method, as well as the definition of the three approximations discussed above, is presented in Sec.~\ref{sec:theoretical_background}.
The computational details are given in Sec.~\ref{sec:comp_det} and the results are discussed in Sec.~\ref{sec:results}.
Conclusions are drawn in Sec.~\ref{sec:conclusion}.
Atomic units are used throughout the manuscript.

%=================================================================%
\section{Theoretical background}
\label{sec:theoretical_background}
%=================================================================%

The sc$GW$ formalism presented here is adapted for periodic systems utilizing the momentum $\vb{k}$-space.
The corresponding molecular formulation follows directly by employing only a single $\vb{k}$ point. Consequently, the sums over $\vb{k}$-points and the associated normalization factors reduce to a single term.
The finite temperature one-body Green's function is defined as
\begin{equation}
  \label{eq:one_body_gf}
    G_{pq}^{\vb{k}}(\tau) = - \frac{1}{Z} \Tr[ e^{-(\beta-\tau)(\hat{H} - \mu\hat{N})} \hat{a}_{p}^{\vb{k}} e^{-\tau(\hat{H} - \mu\hat{N})} (\hat{a}_{q}^{\vb{k}})^\dagger ],
\end{equation}
where $\Tr$ is the trace over the full Fock space, $\tau=\ii t \in [0,\beta]$ is the imaginary time, $\beta$ is the inverse temperature, $\mu$ is the chemical potential, $\hat{H}$ is the Hamiltonian operator, $\hat{N}$ is the particle number operator and $Z$ is the grand-canonical partition function
\begin{equation}
  Z = \Tr[e^{-\beta(\hat{H} - \mu\hat{N})}].
\end{equation}
The operators $\hat{a}_{p}^{\vb{k}}$ and $(\hat{a}_{q}^{\vb{k}})^\dagger$ are the annihilation and creation operators associated with Bloch orbitals $p$ and $q$ and crystal momentum $\vb{k}$.
The different sets of orbitals used in this work will be discussed at the end of this section.
The one-body Green's function in Eq.~\eqref{eq:one_body_gf} is expressed in spatial orbitals  and the following equations will be provided in the restricted formalism.

In the Matsubara formalism, the imaginary-time Green's function is related to the imaginary-frequency Green's function through Fourier transformations
\begin{subequations}
  \begin{align}
    G_{pq}^{\vb{k}}(\ii \omega_n) &= \int_{0}^{\beta} \dd{\tau} G_{pq}^{\vb{k}}(\tau) e^{\ii \omega_n \tau}, \\
    G_{pq}^{\vb{k}}(\tau) &= \frac{1}{\beta} \sum_{n} G_{pq}^{\vb{k}}(\ii \omega_n) e^{- \ii \omega_n \tau},
  \end{align}
\end{subequations}
where $\omega_n = (2n+1)\pi / \beta,~n \in \mathbb{Z}$ are the fermionic Matsubara frequencies.
In practice, the imaginary-frequency and imaginary-time quantities will be represented on the non-uniform sparse IR grid.~\cite{ShiOtsOhz_2017,ChiYosOts_2019,LiWalChi_2020}
The number of points for these grids is determined by a dimensionless parameter $\Lambda$ that is specified for each of the calculations.
The Matsubara Green's function can be obtained through the Dyson equation
\begin{multline}
  \label{eq:dyson_eq}
  [G^{-1}]_{pq}^{\vb{k}}(\ii \omega_n) = (\ii \omega_n + \mu) S_{pq}^{\vb{k}} \\
  - (H_0)_{pq}^{\vb{k}} - (\Sigma_\infty)_{pq}^{\vb{k}} - \Sigma_{pq}^{\vb{k}}(\ii \omega_n),
\end{multline}
where $S_{pq}^{\vb{k}}$ is the overlap matrix, $(H_0)_{pq}^{\vb{k}}$ is the one-body Hamiltonian, $(\Sigma_\infty)_{pq}^{\vb{k}}$ and $\Sigma_{pq}^{\vb{k}}(\ii \omega_n)$ are the static and dynamic self-energies, respectively.
The static self-energy
\begin{equation}
  \label{eq:static_self_energy}
  (\Sigma_\infty)_{pq}^{\vb{k}} = J_{pq}^{\vb{k}} + K_{pq}^{\vb{k}},
\end{equation}
is the sum of the first-order direct diagram
\begin{equation}
  \label{eq:direct_self_energy}
  J_{pq}^{\vb{k}} = \frac{2}{N_{\vb{k}}} \sum_{\vb{k}'} \sum_{Q} \sum_{rs} V_{pq}^{\vb{k}\vb{k}}(Q) \gamma_{rs}^{\vb{k}'} V_{sr}^{\vb{k}'\vb{k}'}(Q),
\end{equation}
and the first-order exchange diagram
\begin{equation}
  \label{eq:exchange_self_energy}
  K_{pq}^{\vb{k}} = - \frac{1}{N_{\vb{k}}} \sum_{\vb{k}'} \sum_{Q} \sum_{rs} V_{pr}^{\vb{k}\vb{k}'}(Q) \gamma_{rs}^{\vb{k}'} V_{sq}^{\vb{k}'\vb{k}}(Q).
\end{equation}
The two first-order self-energies are given in terms of the number of $\vb{k}$-points sampled in the Brillouin zone $N_{\vb{k}}$, the one-body density matrix
\begin{equation}
  \label{eq:1rdm}
  \gamma_{pq}^{\vb{k}} = \Tr[(\hat{a}_{q}^{\vb{k}})^\dagger \hat{a}_{p}^{\vb{k}}] = -\lim_{\tau \to \beta^{-}} G_{pq}^{\vb{k}}(\tau),
\end{equation}
and the density-fitted integrals
\begin{equation}
  U_{pqrs}^{\vb{k}_{p}\vb{k}_{q}\vb{k}_{r}\vb{k}_{s}} = \sum_{Q} V_{pr}^{\vb{k}_p\vb{k}_r}(Q) V_{qs}^{\vb{k}_q\vb{k}_s}(Q),
\end{equation}
where $Q$ is an auxiliary decomposition index, and the two-electron integrals are defined as
\begin{multline}
  U_{pqrs}^{\vb{k}_{p}\vb{k}_{q}\vb{k}_{r}\vb{k}_{s}} = \\
  \int \dd(\vb{r}_1\vb{r}_2) \frac{[\psi_p^{\vb{k}_p}(\vb{r}_1)]^{*}[\psi_q^{\vb{k}_q}(\vb{r}_2)]^{*}\psi_r^{\vb{k}_r}(\vb{r}_1)\psi_s^{\vb{k}_s}(\vb{r}_2)}{\abs{\vb{r}_1 - \vb{r}_2}}.
\end{multline}

In this work, the $GW$ approximation will be used for evaluating the dynamic self-energy $\Sigma_{pq}^{\vb{k}}(\tau)$.
The $GW$ self-energy is defined as
\begin{multline}
  \label{eq:gw_self_energy}
  (\Sigma^{GW})_{pq}^{\vb{k}}(\tau) = - \frac{1}{N_{\vb{k}}} \sum_{\vb{q}} \sum_{rs} \sum_{QQ'} G_{rs}^{\vb{k}-\vb{q}}(\tau) \\
  \times V_{pr}^{\vb{k},\vb{k}-\vb{q}}(Q) \tilde{P}_{QQ'}^{\vb{q}}(\tau) V_{sq}^{\vb{k}-\vb{q},\vb{k}}(Q'),
\end{multline}
using an auxiliary function
\begin{equation}
  \label{eq:interacting_aux_fct}
  \tilde{P}_{QQ'}^{\vb{q}}(\ii\Omega_n) = \sum_{Q''} [1 - \tilde{P}^{\vb{q}}_{0}(\ii\Omega_n)]^{-1}_{QQ''} \tilde{P}^{\vb{q}}_{0,Q''Q'}(\ii\Omega_n),
\end{equation}
where $\Omega_n = 2n\pi / \beta,~n \in \mathbb{Z}$ are the bosonic Matsubara frequencies. The irreducible auxiliary function is defined as
\begin{multline}
  \label{eq:noninteracting_aux_fct}
  \tilde{P}^{\vb{q}}_{0,QQ'}(\tau) = - \frac{2}{N_{\vb{k}}} \sum_{\vb{k}} \sum_{pqrs} V_{rp}^{\vb{k},\vb{k}+\vb{q}}(Q) \\
  \times G^{\vb{k}}_{sr}(-\tau) G^{\vb{k}+\vb{q}}_{pq}(\tau) V_{qs}^{\vb{k}+\vb{q},\vb{k}}(Q').
\end{multline}
As can be readily seen in the above equations, the self-energy depends on $G$ which itself is computed using $\Sigma$ via the Dyson equation.
These equations form the set of equations that need to be solved self-consistently to obtain the sc$GW$ one-body Green's function.

The FC and FVO approximations are obtained by restricting the orbital indices, both internal and external, in Eqs.~\eqref{eq:gw_self_energy} and \eqref{eq:noninteracting_aux_fct}.
Similarly, the auxiliary basis truncation of the NAF approximation corresponds to restricting both internal and external auxiliary indices in Eqs.~\eqref{eq:gw_self_energy}, \eqref{eq:interacting_aux_fct} and \eqref{eq:noninteracting_aux_fct}.
We emphasize that in this work the static self-energy [see Eq.~\eqref{eq:static_self_energy}] and Dyson equation~\eqref{eq:dyson_eq} (thus the Green’s function) remain evaluated in the full orbital and auxiliary basis, without any FC, FVO and NAF approximations.

The sc$GW$ equations are invariant under unitary rotation of the orbitals and of the auxiliary basis. 
Because they truncate the orbital space, the FC and FVO approximations break the former invariance.
In other words, the independence on the choice of orbitals of sc$GW$ is lost once the FC or the FVO approximation is applied.
Similarly, when the auxiliary basis is truncated, \textit{i.e.} when the NAF approximation is used, the corresponding sc$GW$ results depend on the choice of auxiliary basis representation.

The various choices of orbital basis considered in this work will now be presented.
The simplest choice is to use the underlying one-body basis set without any transformation.
In this work, these will be periodic atom-centered Gaussian-type AOs
\begin{equation}
  \psi_p^{\vb{k}}(\vb{r}) = \sum_{\vb{R}} \psi_p^{\vb{R}}(\vb{r}) e^{\ii \vb{k} \cdot \vb{R}},
\end{equation}
where $\psi_p^{\vb{R}}(\vb{r})$ is a Gaussian orbital centered in unit cell $\vb{R}$.
This basis set is non-orthogonal, and it can be orthogonalized through the symmetric L\"{o}wdin procedure.
The corresponding orthogonalized set will be denoted as symmetric atomic orbitals (SAO) hereafter.
The crystalline orbitals, also referred to as MOs, correspond to linear combinations of AOs and are obtained through diagonalization of a one-electron Hamiltonian, which in this case will always be the Hartree-Fock (HF) mean-field Hamiltonian.

The last set of orbitals to be considered are the NOs, which are defined as the orbitals that diagonalize the one-body reduced density matrix (see Eq.~\eqref{eq:1rdm}).
In this work, the density matrix is determined at the $G_0W_0$@HF level (without diagonal approximation), \textit{i.e.}, after a single iteration of the sc$GW$ algorithm using a HF starting point.
Note that the Fock matrix is not diagonal in the NO basis, so usually the NOs are recanonicalized such that the Fock matrix is diagonal in a truncated NO space.
The sc$GW$ method does not require a diagonal Fock matrix, so here, no recanonicalization is performed after the diagonalization of the density matrix.

In this work, for a given auxiliary basis set, the effect of auxiliary basis truncation will be assessed for the regular unchanged auxiliary basis, as given by the density fitting algorithm alone, and for the natural auxiliary basis.
The vectors spanning the latter are obtained by diagonalizing the following matrix
\begin{equation}
  W_{PQ} = \sum_{pq} \sum_{\vb{k},\vb{k}'} V_{pq}^{\vb{k},\vb{k}'}(P) V_{pq}^{\vb{k},\vb{k}'}(Q).
\end{equation}
Note that this rotation is $\vb{k}$ independent.
The magnitudes of the eigenvalues of the $W_{PQ}$ matrix are then used to define the truncation criterion for the auxiliary basis.
To ensure that this truncation criterion is transferable, the eigenvalues $\lambda_i$ are always rescaled as $\lambda_i / \lambda_{\max{}}$ such that the largest eigenvalue $\lambda_{\max{}}$ is equated to one before truncation.

\begin{table*}
  \centering
  \caption{Mean signed error (MSE), mean absolute error (MAE), standard deviation (Std) and maximum error (Max) of various approximate sc$GW$ with respect to the parent sc$GW$ for the IPs (in \si{\eV}) of the Bruneval 34 set of molecules in the cc-pVXZ (X=D, T and Q) basis sets.
  The percentage (Pct) column corresponds to the average percentage of truncated virtual orbitals (resp. auxiliary functions) for a given FNO (resp. NAF) truncation criterion.}
  \label{tab:tab2}
    \begin{ruledtabular}
    \begin{tabular}{lccccccccccccccc}
      & \mc{5}{c}{cc-pVDZ} & \mc{5}{c}{cc-pVTZ} & \mc{5}{c}{cc-pVQZ} \\
      \cline{2-6} \cline{7-11} \cline{12-16}
      \mcc{} & \ce{MSE} & \ce{MAE} & \ce{Std} & \ce{Max} & \ce{Pct} & \ce{MSE} & \ce{MAE} & \ce{Std} & \ce{Max} & \ce{Pct} & \ce{MSE} & \ce{MAE} & \ce{Std} & \ce{Max} & \ce{Pct} \\
      \hline
      FC AO  & 0.18 & 0.18 & 0.08 & 0.34 &  &      &      &      &      &  &      &      &      &      &  \\
      FC SAO & 0.06 & 0.06 & 0.02 & 0.10 &  & 0.22 & 0.22 & 0.12 & 0.47 &  & 0.20 & 0.20 & 0.13 & 0.56 &  \\
      FC MO  & 0.00 & 0.00 & 0.00 & 0.01 &  & 0.00 & 0.01 & 0.01 & 0.03 &  & 0.00 & 0.01 & 0.01 & 0.04 &  \\
      FC NO  & 0.00 & 0.01 & 0.01 & 0.05 &  & 0.00 & 0.01 & 0.01 & 0.04 &  & 0.00 & 0.01 & 0.01 & 0.04 &  \\
      \hline
      FNO 99.9\% & \m0.00 & 0.00 & 0.01 & 0.03 & \z4\% & 0.00 & 0.00 & 0.01 & 0.03 & 10\% & 0.00 & 0.00 & 0.00 & 0.01 & 19\% \\
      FNO 99.5\% &  -0.02 & 0.02 & 0.02 & 0.05 &  12\% & 0.00 & 0.01 & 0.02 & 0.10 & 22\% & 0.01 & 0.02 & 0.01 & 0.03 & 36\% \\
      FNO 99.0\% &  -0.01 & 0.02 & 0.02 & 0.05 &  16\% & 0.01 & 0.02 & 0.03 & 0.12 & 30\% & 0.03 & 0.03 & 0.01 & 0.05 & 46\% \\
      FNO 95.0\% & \m0.02 & 0.04 & 0.06 & 0.25 &  35\% & 0.07 & 0.08 & 0.05 & 0.17 & 56\% & 0.09 & 0.09 & 0.04 & 0.16 & 71\% \\
      FNO 90.0\% & \m0.05 & 0.07 & 0.07 & 0.25 &  47\% & 0.14 & 0.14 & 0.06 & 0.28 & 70\% & 0.17 & 0.17 & 0.07 & 0.30 & 81\% \\
      FNO 75.0\% & \m0.04 & 0.13 & 0.14 & 0.27 &  65\% & 0.18 & 0.19 & 0.12 & 0.36 & 83\% & 0.27 & 0.27 & 0.10 & 0.45 & 91\% \\
      \hline
      NAF \num{1e-5} & 0.00 & 0.00 & 0.00 & 0.00 & 27\% & 0.00 & 0.00 & 0.01 & 0.03 & 16\% & 0.00 & 0.00 & 0.00 & 0.00 & 12\% \\
      NAF \num{1e-4} & 0.00 & 0.00 & 0.00 & 0.00 & 44\% & 0.00 & 0.00 & 0.00 & 0.01 & 26\% & 0.00 & 0.00 & 0.00 & 0.00 & 20\% \\
      NAF \num{1e-3} & 0.01 & 0.01 & 0.01 & 0.03 & 63\% & 0.02 & 0.02 & 0.01 & 0.05 & 48\% & 0.02 & 0.02 & 0.01 & 0.05 & 44\% \\
      NAF \num{5e-3} & 0.08 & 0.08 & 0.06 & 0.23 & 78\% & 0.11 & 0.11 & 0.05 & 0.20 & 72\% & 0.12 & 0.12 & 0.06 & 0.24 & 72\% \\
      NAF \num{1e-2} & 0.17 & 0.17 & 0.10 & 0.40 & 86\% & 0.20 & 0.20 & 0.09 & 0.37 & 81\% & 0.25 & 0.25 & 0.11 & 0.48 & 82\% \\
      NAF \num{5e-2} & 0.41 & 0.41 & 0.14 & 0.72 & 95\% & 0.52 & 0.52 & 0.17 & 0.97 & 95\% & 0.61 & 0.61 & 0.20 & 1.16 & 96\% \\
      \hline
      FC/99.0\%/\num{1e-3} & 0.00 & 0.02 & 0.02 & 0.05 &  & 0.03 & 0.04 & 0.03 & 0.11 &  & 0.05 & 0.05 & 0.02 & 0.09 & 
    \end{tabular}
  \end{ruledtabular}
\end{table*}

%=================================================================%
\section{Computational details}
\label{sec:comp_det}
%=================================================================%

All the sc$GW$ calculations in this work have been performed with a development branch of the \texttt{GREEN} software,~\cite{YehIskZgi_2022,IskYehPok_2025,HarJazMar_2026} which relies on PySCF version 2.14.0 for generating the one- and two-electron integrals.~\cite{SunBerBlu_2018,SunZhaBan_2020,SunHerWu_2026}

%%%%%%%%%%%%%%%%%%%%%%%%%%%%%%%%%%%%%%%%%%%%%%%%%%
\subsection{Molecules}
\label{sec:}
%%%%%%%%%%%%%%%%%%%%%%%%%%%%%%%%%%%%%%%%%%%%%%%%%%

Two different benchmark sets are considered for molecular calculations: a set of 34 small molecules (containing second- and third-row atoms),~\cite{BruMar_2013} and a set of 24 medium-sized organic acceptor molecules.~\cite{RicMarDol_2016,GalMarRin_2016,KniWanGal_2016,DolDiaZak_2016}
They will be referred to as Bruneval 34 and Acceptor 24, respectively.
The Bruneval 34 set was used in Ref.~\citenum{BruMar_2013} to benchmark several $GW$ variants.
This set was built as a small subset of the famous G2 set, and as such, the geometries have been optimized at the MP2 level with the 6-31G(d) basis set.~\cite{CurRedRag_1998}
The calculations for these 34 molecules are performed in the cc-pVXZ (X=D, T and Q) basis sets with the corresponding cc-pVXZ-JKFIT as auxiliary basis sets.~\cite{Dun_1989,WooDun_1993,Wei_2002}
These latter are not available for \ce{Li} and \ce{Na}, so an even-tempered basis with geometric progression ratio $\beta=2$ was used as an auxiliary basis set.
The geometries of the Acceptor 24 set have been optimized at the B3LYP/6-311$^{**}$ level.~\cite{KniWanGal_2016}
The calculations for this set are performed in the aug-cc-pVDZ basis set with the aug-cc-pVDZ-JKFIT auxiliary basis set.~\cite{KenDunHar_1992,Wei_2002}
For both sets, the FC approximation uses \ce{[He]}=$1s^2$ and \ce{[Ne]}=$1s^2 2s^2 2p^6$ cores for second- and third-row atoms, respectively.

The sc$GW$ calculations for these two sets were converged using commutator
direct inversion in the iterative subspace (CDIIS)~\cite{PokYehZgi_2022} and a $10^{-7}$ a.u. threshold for the total energy.
The temperature was set to $\beta=1000$~a.u.$^{-1}$ and the IR cutoff parameter for the imaginary-time grid to $\Lambda=10^{5}$, which corresponds to 144 imaginary-time grid points.
The Nevanlinna analytic continuations for both sets were performed using $\eta=0.005$~a.u. and 30001 uniform real-frequency points between $-$2 and 2~a.u.~\cite{FeiYehGul_2021,FeiYehZgi_2021}

%%%%%%%%%%%%%%%%%%%%%%%%%%%%%%%%%%%%%%%%%%%%%%%%%%
\subsection{Solids}
\label{sec:}
%%%%%%%%%%%%%%%%%%%%%%%%%%%%%%%%%%%%%%%%%%%%%%%%%%

Periodic sc$GW$ calculations have been performed for a set of 9 semiconductors and insulators:
\ce{Si} in the diamond lattice; \ce{SiC}, \ce{BN}, \ce{AlP}, \ce{ZnS}, \ce{GaN} and \ce{GaP} in the zincblende lattice; \ce{MgO} and \ce{LiCl} in the rocksalt lattice.
The corresponding lattice constants are given in the \SupInf{}.

These calculations are performed in the cc-pVTZ basis set.~\cite{Dun_1989,WooDun_1993,WilWooPet_1999,WeiKohHat_2002}
As commonly done,~\cite{GolWanYe_2022,LiZhaEva_2026} for \ce{LiCl} and \ce{MgO} the two basis functions with exponents smaller than 0.05 were discarded to avoid linear dependencies.
For \ce{BN}, the two exponents smaller than 0.1 were removed. % and \ce{AlN}
The cc-pVTZ-RIFIT auxiliary basis set was used for the periodic density fitting, except for \ce{LiCl} and \ce{MgO}, which used an even-tempered Gaussian basis with geometric progression ratio $\beta=2$ to avoid linear dependencies.
The FC approximation uses the \ce{[He]} and \ce{[Ne]} cores for second- and third-row atoms, respectively.
For the fourth-row atoms, the \ce{[Ar]}=$1s^2 2s^2 2p^6 3s^2 3p^6$ core electrons are frozen.

The calculations for \ce{Si} are performed for $n\times n\times n$ ($n$=2,~\dots,~6) Monkhorst-Pack $\vb{k}$-meshes.~\cite{MonPac_1976}
The band structure was obtained starting from the $6\times6\times6$ $\vb{k}$-mesh via Wannier interpolation in the AO basis using 200 points on the band path.
A $4\times4\times4$ $\vb{k}$-mesh was employed for all the other solids.
The corresponding band gaps were obtained without employing Wannier interpolation, as for these systems they correspond to energy differences between two special points that are part of the $4\times4\times4$ $\vb{k}$-mesh.
All the periodic calculations in this manuscript rely on the use of spatial and time-reversal symmetry,~\cite{DonGul_2025,HarJazMar_2026} and on the Ewald summation for the treatment of the Fock exchange divergence.

To lessen the computational cost of periodic calculations when compared to molecules, a looser $10^{-6}$ a.u. threshold was used for the convergence of the total energy.
For solids containing fourth-row atoms (\ce{ZnS}, \ce{GaN} and \ce{GaP}) a larger $\Lambda=10^{6}$, corresponding to 178 imaginary-time grid points, IR cutoff parameter was employed while the same $\Lambda=10^{5}$ as for molecules was used for all the remaining solids.
The temperature was set to $\beta=1000$~a.u.$^{-1}$ and the Nevanlinna analytic continuations were performed using $\eta=0.01$~a.u. and 10001 uniform real-frequency points between $-$1 and 1~a.u.~\cite{FeiYehGul_2021,FeiYehZgi_2021}

%=================================================================%
\section{Results}
\label{sec:results}
%=================================================================%

%%%%%%%%%%%%%%%%%%%%%%%%%%%%%%%%%%%%%%%%%%%%%%%%%%
\subsection{Principal IPs and EAs of molecules}
\label{sec:molecules}
%%%%%%%%%%%%%%%%%%%%%%%%%%%%%%%%%%%%%%%%%%%%%%%%%%

%--------------------------%
\subsubsection{Bruneval 34}
\label{sec:bruneval34}
%--------------------------%

We evaluate the FC error for IPs at the sc$GW$ level on the set of 34 small molecules containing second- and third-row atoms of Ref.~\citenum{BruMar_2013}.
The corresponding statistics, for the four possible choices of orbitals discussed in Sec.~\ref{sec:theoretical_background}, are reported in the first part of Table~\ref{tab:tab2}.
In the cc-pVQZ basis set, the mean absolute error (MAE) associated with the FC approximation in the MO basis is \SI{0.01}{eV} at the sc$GW$ level.
Using the same set, the authors of Ref.~\citenum{BruMar_2013} have shown that the FC error in the MO basis was on average \SI{0.016}{eV} for $G_0W_0$ IPs in the cc-pVQZ basis set.
A similar order of magnitude was obtained with the GW100 benchmark set in Ref.~\citenum{TolNieNeu_2024}.
Therefore, the FC error is of the same order of magnitude for the sc$GW$ and $G_0W_0$ methods which shows that it does not get amplified during self-consistency.
Note also that the statistical descriptors in the cc-pVDZ and cc-pVTZ basis sets are comparable showing that this order of magnitude for the FC error is somewhat independent of the basis set.
In addition, no large outliers appear, as the maximal error for this set and these three basis sets is \SI{0.04}{\eV}.
This error is obtained for \ce{Na2}, which has only two valence occupied orbitals, when using the \ce{Ne} core.
These errors are still slightly below \SI{1}{kcal/mol}$\approx$\SI{0.043}{\eV}, which is customarily defined as the desired threshold for chemical accuracy.

While wavefunction methods such as Møller-Plesset perturbation theory or coupled-cluster theory are naturally formulated in the MO basis, the sc$GW$ method can be formulated in any one-body basis set without additional complications.
As such, the sc$GW$ implementation of the \texttt{GREEN} software was initially performed in the AO basis to avoid any integral transformation.
As mentioned in Sec.~\ref{sec:theoretical_background}, once the FC approximation is introduced the sc$GW$ results do depend on the choice of orbitals.
Using the AO basis, the FC sc$GW$ calculations could be converged only for 15 out of the 34 molecules in the cc-pVDZ basis set, while none of them converged in the larger basis sets.

When the SAO basis is used, convergence can be achieved for all cases considered here.
Unfortunately, as can be seen in Table~\ref{tab:tab2}, the MAE is one order of magnitude larger than that for the MO basis.
For the sake of completeness, the FC errors for sc$GW$ in the NO basis are also reported, but they show almost no statistical difference when compared to the MO basis.

The second part of Table~\ref{tab:tab2} corresponds to the errors introduced by freezing high-lying virtual orbitals.
It is well-known from the literature, and it is confirmed in the \SupInf{}, that this approximation is really crude in the MO basis.
Hence, every FVO calculation hereafter will be performed in the NO basis and will be referred to as frozen natural orbital (FNO).
To define the FNO truncation criterion, the \(N_{\text{vir}}\) virtual orbitals are first ranked in descending order of their virtual natural occupation numbers, \(n_a\).
The number of retained virtual orbitals, \(N_{\text{FVO}}\), is then determined by requiring that their cumulative occupation accounts for at least a specified fraction $n_f$ (e.g., 99\%) of the total virtual occupation, i.e., $\sum_{a=1}^{N_{\text{FVO}}} n_a \geq n_f \sum_{a=1}^{N_{\text{vir}}} n_a.$

Table~\ref{tab:tab2} displays the statistical descriptors of the errors obtained using various percentages for the truncation criterion as well as the associated mean percentage of removed virtual orbitals.
It shows that to get a MAE below \SI{0.043}{eV}, one should use a truncation criterion of 99\% or higher.
Based on this limited benchmark set, this truncation criterion seems to be transferable across different basis sets.
For the larger basis sets, this leads to a much larger percentage of virtual orbitals discarded on average.
Note that this mean percentage is associated with a large standard deviation.
In other words, the number of dropped orbitals varies significantly across different molecules.

The third approximation that will be assessed on this test set is the impact of truncation of the auxiliary basis.
The results for NAF are given in the last section of Table~\ref{tab:tab2} while the results in the canonical auxiliary basis are reported in the \SupInf{}.
The NAF MAE is shown to monotonically increase with the truncation criterion.
Similar to the FNO approximation, we seek to find a default threshold that leads to a MAE below \SI{0.043}{eV}.
According to this benchmark set, discarding every NAF associated with scaled eigenvalues below \num{1e-3} can be set as a default threshold as it leads to 0.01, 0.02 and \SI{0.02}{eV} MAEs for the cc-pVXZ (X=D,T,Q) basis sets, respectively.
Finally, note that the average percentage of natural auxiliary functions that can be safely discarded decreases as the basis set size is increased. 
Still, in the cc-pVQZ basis set, this corresponds to almost half of the auxiliary basis functions on average.

To conclude this part on the Bruneval 34 set, we consider the combination of the three approximations.
This is done using the default thresholds determined so far, namely, \num{1e-3} and 99.0\% for NAF and FNO truncation, respectively.
The corresponding results can be found in the last row of Table~\ref{tab:tab2}.
The MAEs are 0.02, 0.04 and \SI{0.05}{eV} for the cc-pVXZ (X=D,T,Q) basis sets, respectively.
This shows that the combination of the three approximations remains in the targeted range of accuracy.
The associated average speedup factor, for each sc$GW$ iteration, is 8.4 in the cc-pVQZ basis.

%--------------------------%
\subsubsection{Acceptor 24}
\label{sec:acceptor24}
%--------------------------%

\begin{table}[b]
  \caption{Mean signed error (MSE), mean absolute error (MAE), standard deviation (Std) and maximum error (Max) of various approximate sc$GW$ with respect to the parent sc$GW$ for the EAs (in \si{\eV}) of the Acceptor 24 set of molecules in the aug-cc-pVDZ basis set.
  The percentage (Pct) column corresponds to the average percentage of truncated virtual orbitals (resp. auxiliary functions) for a given FNO (resp. NAF) truncation criterion.}
  \label{tab:tab3}
    \begin{ruledtabular}
    \begin{tabular}{lccccc}
      \mcc{} & MSE & MAE & Std & Max & Pct \\
      \hline
      FC SAO &  -0.07 & 0.14 & 0.19 & 0.60 &  \\ 
      FC MO  & \m0.00 & 0.00 & 0.00 & 0.00 &  \\ 
      FC NO  & \m0.00 & 0.00 & 0.00 & 0.01 &  \\ 
      \hline
      FNO 99.95\% & \m0.00 & 0.00 & 0.00 & 0.01 & 19\% \\
      FNO 99.9\%  & \m0.01 & 0.01 & 0.00 & 0.01 & 23\% \\
      FNO 99.5\%  & \m0.04 & 0.04 & 0.01 & 0.06 & 34\% \\
      FNO 99.0\%  & \m0.07 & 0.07 & 0.01 & 0.10 & 41\% \\
      FNO 95.0\%  & \m0.21 & 0.21 & 0.05 & 0.28 & 62\% \\
      FNO 90.0\%  & \m0.31 & 0.31 & 0.05 & 0.38 & 71\% \\
      FNO 75.0\%  & \m0.79 & 0.79 & 0.06 & 0.89 & 83\% \\
      \hline
      NAF \num{1e-5} & 0.00 & 0.00 & 0.00 & 0.00 & 35\% \\
      NAF \num{1e-4} & 0.00 & 0.00 & 0.00 & 0.00 & 57\% \\
      NAF \num{1e-3} & 0.02 & 0.02 & 0.01 & 0.05 & 81\% \\
      NAF \num{5e-3} & 0.19 & 0.19 & 0.05 & 0.30 & 92\% \\
      NAF \num{1e-2} & 0.31 & 0.31 & 0.05 & 0.39 & 95\% \\
      NAF \num{5e-2} & 0.73 & 0.73 & 0.14 & 0.97 & 99\% \\
      \hline
      FC/99.5\%/\num{1e-3} & 0.07 & 0.07 & 0.01 & 0.10 &  
    \end{tabular}
  \end{ruledtabular}
\end{table}

%%% FIG 1 %%%
\begin{figure*}
	\includegraphics[width=\linewidth]{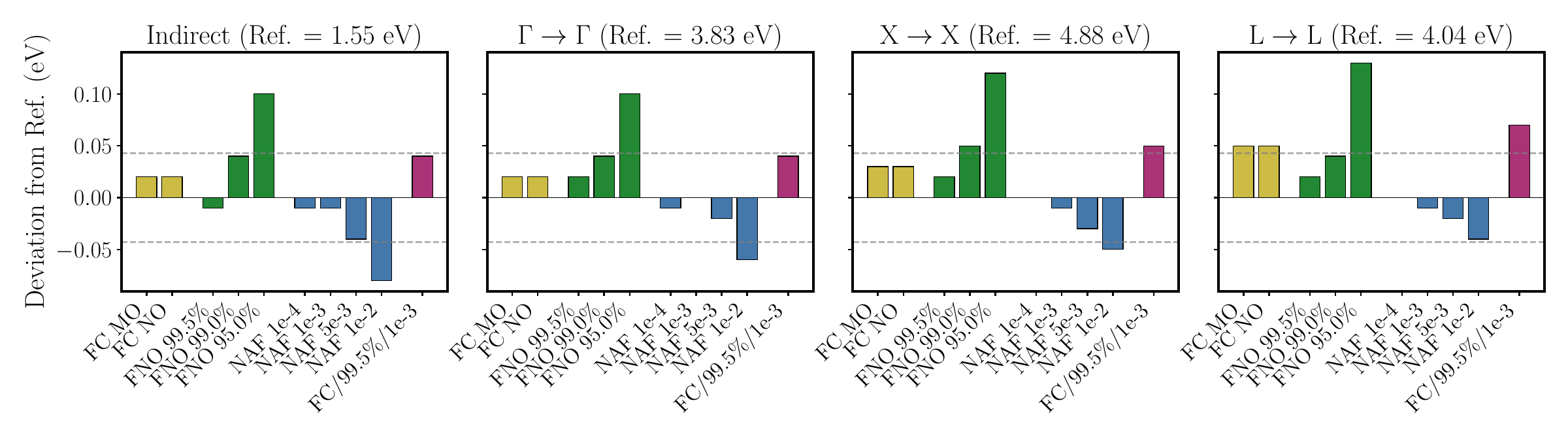}
	\caption{Histogram of errors on the fundamental indirect band gap, as well as direct band gaps at point $\Gamma$, $X$ and $L$, of bulk silicon for various FC, FNO and NAF truncations. These calculations use the cc-pVTZ basis set and a $6\times6\times 6$ $\vb{k}$-mesh.}
	\label{fig:fig1}
\end{figure*}

The previous subsection discussed in detail the error of the FC, FNO and NAF approximations for sc$GW$ IPs.
Now, the influence of these approximations on EAs will be assessed.
To do so, we will use the so-called Acceptor 24 set and the aug-cc-pVDZ basis set.
This benchmark set is composed of 24 medium-sized organic acceptor molecules which can all bind at least one electron, \textit{i.e.} their principal EA is positive.~\cite{RicMarDol_2016,GalMarRin_2016,KniWanGal_2016,DolDiaZak_2016}
This set has been used, for example, in the $GW$ community to benchmark the accuracy of vertex corrections to the $GW$ self-energy for EAs.~\cite{WanRinRen_2021,ForVis_2022,BruFor_2024,For_2025}
For the three approximations considered in this work, the statistical descriptors of the errors on sc$GW$ EAs are reported in Table~\ref{tab:tab3}.
The corresponding results for IPs of this set are reported in the \SupInf{}.

The results associated with the FC approximation for EAs closely follow the observations made for IPs in Table~\ref{tab:tab2}.
Again, the FC sc$GW$ calculations could not be converged in AO while SAO leads to a MAE of \SI{0.14}{\eV}.
This latter MAE is much larger than the MO (\SI{0.00}{\eV}) and NO (\SI{0.00}{\eV}) ones.

On the other hand, the impact of the FNO approximation on EAs is far more significant than for IPs.
The 99\% truncation criterion identified as a potential default threshold for IPs leads to a MAE of \SI{0.07}{\eV} for EAs of the Acceptor 24 set, while the same criterion yields a MAE of \SI{0.02}{\eV} for IPs of this set (see \SupInf{}).
Therefore, a more conservative 99.5\% default threshold should be set for EAs.
This does not mean that the FNO approximation is ill-suited for EAs,~\cite{MonHolKlo_2023,MukMajDut_2026} but rather that the possible savings due to the FNO approximation are somewhat smaller than for IPs.
Such a trend could have been deduced since the description of EAs requires more diffuse orbitals and, hence, requires more virtual orbitals to be described properly.
Nonetheless, Table~\ref{tab:tab3} shows that it is possible to truncate 20-30\% of the orbital basis without significant error when computing sc$GW$ EAs.
This truncation is associated with an average speedup factor of 2.1 for each sc$GW$ iteration.

Table~\ref{tab:tab3} also displays the statistical descriptors for various NAF truncation criteria.
The \num{1e-3} threshold, which was determined as a default criterion for IPs in the previous subsection, seems to be transferable to EAs, as it leads to a MAE of \SI{0.02}{\eV} for this set.
This corresponds to an impressive truncation of 81\% of the auxiliary basis, showing that the aug-cc-pVDZ-JKFIT basis set is definitely too large. 
Once this \num{1e-3} threshold is combined with the FC and 99.5\% FNO approximations, this leads to a MAE of \SI{0.07}{eV} (see last row of Table~\ref{tab:tab3}).
In this case the combination of approximations leads to a MAE slightly above our accuracy criterion.
However, it is associated with an impressive average speedup factor of 26 per sc$GW$ iteration, mostly originating from the NAF truncation.

%%%%%%%%%%%%%%%%%%%%%%%%%%%%%%%%%%%%%%%%%%%%%%%%%%
\subsection{Band gaps of solids}
\label{sec:solids}
%%%%%%%%%%%%%%%%%%%%%%%%%%%%%%%%%%%%%%%%%%%%%%%%%%

%%% FIG 2 %%%
\begin{figure*}
	\includegraphics[width=0.9\linewidth]{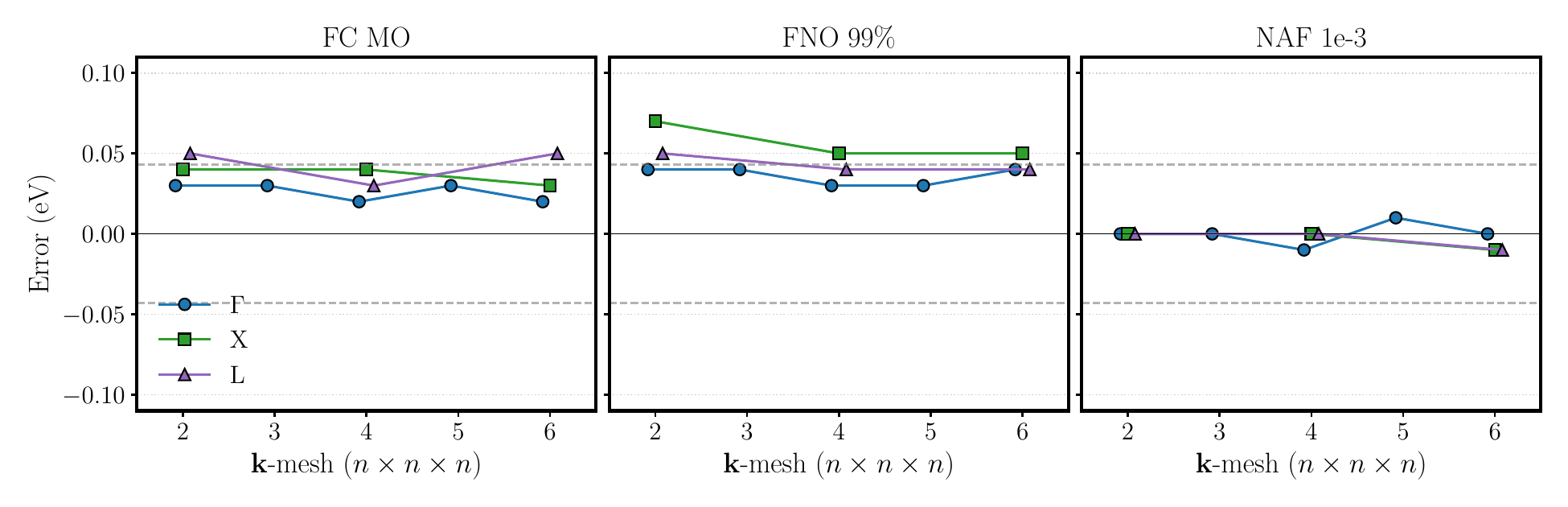}
	\caption{Errors on direct band gaps (in \si{\eV}) for three approximations of sc$GW$ (frozen core in molecular orbitals, frozen virtual orbitals with 99\% criterion and natural auxiliary functions with 1e-3 criterion) for bulk Si in the cc-pVTZ basis set as a function of $n$, the size of the $\vb{k}$-mesh.}
	\label{fig:fig2}
\end{figure*}

We now examine the accuracy of the FC, FNO, and NAF approximations for solid-state systems.
Although we restrict our analysis here to all-electron calculations, FNO and NAF are equally applicable to basis sets built on pseudopotential descriptions of the core electrons.
Based on molecular observations and some preliminary calculations, the FC error for solids will be assessed only in MO and NO bases.

The impact of the FC, FNO and NAF approximations is first scrutinized on bulk silicon with a $6\times6\times6$ $\vb{k}$-mesh.
In Figure~\ref{fig:fig1}, we show the error on the indirect fundamental band gap for various truncation criteria.
In addition, we consider the direct band gaps at special points $\Gamma$, $X$ and $L$, which are present in the $6\times6\times6$ $\vb{k}$-mesh, to ensure that the observed errors for the fundamental gap are not affected by the Wannier interpolation error.%~\footnote

As expected, we observe that the errors are growing almost monotonically when going from 99.5\% to 95\% for FNO and from \num{1e-4} to \num{1e-2} for NAF.
Figure~\ref{fig:fig1} evidences that the default NAF threshold for molecules, \textit{i.e.} \num{1e-3}, leads to an error of at most \SI{0.01}{\eV}.
Such a truncation corresponds to using only 119 of the 244 auxiliary basis functions.
In this case, this truncation led to speedups of 2.5$\times$ for each sc$GW$ iteration.

The molecule study demonstrated that a 99\% truncation criterion can be used for IPs but a more conservative 99.5\% is needed for EAs.
In this section, we are evaluating band gaps, which involve both IP and EA values, consequently, it is expected that the more conservative EA criterion might be necessary.
Indeed, Fig.~\ref{fig:fig1} shows that the 99.5\% truncation criterion leads to an error of at most \SI{0.02}{\eV} while an error larger than \SI{0.043}{\eV} for the $X\to X$ gap is obtained with the 99\% truncation criterion.
Unfortunately, these truncation criteria correspond to truncating only 6 and 10 out of 54 virtual orbitals, so in this case, the FNO approximation does not lead to substantial savings.
This could have been expected, as the FNO approximation is not as efficient for EAs, and hence band gaps, as it is for IPs as shown in Sec.~\ref{sec:molecules}.
In addition, the FNO leads to larger savings for larger basis sets; however, large Gaussian basis sets are not standard for solids yet, usually due to problems arising from linear dependencies.~\cite{DagCivMas_2020,ZhoGulZgi_2021,YeBer_2022,YuZhaZha_2026}

In each of the panels of Fig.~\ref{fig:fig1}, the right-most (magenta) bar corresponds to a calculation using the FC approximation combined with the FNO and NAF truncations according to the criteria of 99.5\% and \num{1e-3}, respectively.
This combination of the various default thresholds yields an error on the fundamental band gap of bulk silicon of \SI{0.04}{\eV} while each sc$GW$ iteration was on average 4 times faster than in the parent calculation.
It should be stressed that the magnitude of this error is comparable to the band structure error due to the analytic continuation.
Indeed, the analytic continuation procedure is an ill-conditioned, numerical problem, and it is amplified in the one-body basis sets that are nearly linearly dependent, as is usually the case for periodic solids.
Moreover, it should be noted that for multiple solids the experimentally obtained band gaps also display measurement uncertainties comparable to the truncation error observed here; for example, see Refs.~\citenum{EasFre_1975,SawAll_1984,LadHen_1988,SheShiJep_1990,SheLisDes_1991,VanPotEsk_1991,SheDes_1995}.

Before evaluating the accuracy of these aforementioned approximations on a benchmark set, the $\vb{k}$-dependence of these errors is studied using the example of bulk silicon.
In Figure~\ref{fig:fig2}, we report the error of the direct band gap at special points $\Gamma$, $X$ and $L$ for $\vb{k}$-meshes $n\times n\times n$ (n=2,~\dots,~6).
The indirect band gap is not considered here, as it does not involve two special points, and the Wannier interpolation cannot be relied upon for smaller $\vb{k}$-meshes.
Similarly, the $X$ and $L$ special points are not part of $n=3$ and 5 meshes, so they are reported only for $n=2$, 4, and 6.
It is readily visible in Fig.~\ref{fig:fig2} that the error associated with each of these three approximations is $\vb{k}$-independent.
Hence, we conclude that it is sufficient to benchmark these approximations using the smaller $4\times 4\times 4$ $\vb{k}$-mesh.

In Table~\ref{tab:tab5}, we report the errors, as well as the associated MAEs, of the FC, FNO and NAF approximations for 8 periodic systems in the cc-pVTZ basis set.
For \ce{SiC}, \ce{BN} and \ce{AlP} the $\Gamma\to X$ gap was used while the $\Gamma\to\Gamma$ gap was considered for \ce{MgO}, \ce{LiCl}, \ce{GaN} and \ce{ZnS}.
The gap values for \ce{GaP} are the $\Gamma\to L$ ones.
In the MO basis, the FC approximation is associated with a \SI{0.05}{\eV} MAE showing that the FC leads to larger errors in periodic systems than in the molecular ones.
The two largest FC errors, 0.07 and \SI{0.19}{\eV}, are obtained for \ce{LiCl} and \ce{MgO}, respectively. 
The \ce{Mg} atom using a \ce{[Ne]} core has only two valence electrons correlated.
If a \ce{[He]} core is used instead, the FC MO error drops down to \SI{-0.02}{\eV}.
Similarly, in \ce{LiCl} the FC error is only \SI{0.02}{\eV} if the $1s$ electrons of \ce{Li} are correlated.
Using these two smaller cores, the FC MO MAE becomes \SI{0.02}{\eV}.
Hence, in periodic systems, for atoms of the first two columns it is not recommended to use a core corresponding to the closest noble gas atom.

\begin{table*}
    \caption{Errors (in \si{\eV}), as well as the associated mean absolute error (MAE), of various approximate sc$GW$ with respect to the parent sc$GW$ (Ref.) for the band gaps of 8 simple semiconductors and insulators in the cc-pVTZ basis set.
    The percentage (Pct) column corresponds to the average percentage of truncated orbitals (resp. auxiliary functions) for a given FNO (resp. NAF) truncation criterion.}
    \label{tab:tab5}
    \begin{ruledtabular}
    \begin{tabular}{lcccccccccc}
        \mcc{} & \ce{SiC} & \ce{BN} & \ce{AlP} & \ce{MgO} & \ce{LiCl} & \ce{GaN} & \ce{GaP} & \ce{ZnS} & \ce{MAE} & \ce{Pct} \\
        \hline
        Ref.        & 6.26 & 10.35 & 4.64 & 9.45 & 10.11 & 4.51 & 5.14 & 4.83 &  &  \\
        \hline    
        FC MO       & \m0.01 & \m0.01 & \m0.03 & \m0.19 & 0.07 &  -0.01 & \m0.02 & \m0.05 & 0.05 &  \\
        FC NO       & \m0.10 &        &  -0.10 & \m0.18 & 0.07 &        &  -0.07 & \m0.21 & 0.12 &  \\
        FC VNO      & \m0.01 & \m0.00 & \m0.03 & \m0.19 & 0.07 &  -0.01 & \m0.02 & \m0.05 & 0.05 &  \\
        \hline
        FVNO 99.5\% & \m0.05 &  -0.02 & \m0.02 & \m0.03 & 0.04 &  -0.02 & \m0.03 & \m0.03 & 0.03 & 11\% \\
        FVNO 99.0\% & \m0.05 &  -0.03 & \m0.05 & \m0.07 & 0.06 &  -0.02 & \m0.04 & \m0.05 & 0.05 & 18\%\\
        FVNO 95.0\% &  -0.07 & \m0.40 & \m0.10 & \m0.30 & 0.34 &  -0.04 & \m0.06 & \m0.09 & 0.18 & 46\%\\
        \hline
        NAF \num{1e-4} &  -0.01 & \m0.03 & \m0.00 & \m0.01 & 0.09 & \m0.01 & \m0.00 & \m0.00 & 0.02 & 21\%\\
        NAF \num{1e-3} &  -0.01 & \m0.04 &  -0.01 & \m0.01 & 0.10 &  -0.01 &  -0.02 &  -0.03 & 0.03 & 46\%\\
        NAF \num{5e-3} &  -0.03 & \m0.01 &  -0.05 &  -0.05 & 0.07 &  -0.08 &  -0.03 &  -0.10 & 0.05 & 70\% \\
        \hline
        FC/99.5\%/\num{1e-3} & \m0.03 & \m0.05 & \m0.05 & \m0.02 & 0.16 & -0.01 & \m0.03 & \m0.07 & 0.05 \\
    \end{tabular}
    \end{ruledtabular}
\end{table*}

It was shown in Fig.~\ref{fig:fig1} that the FC error for \ce{Si} is similar in the MO and NO basis.
However, we have observed that for most systems in this set the NO basis defined in Sec.~\ref{sec:theoretical_background} led to larger FC errors as shown by its \SI{0.12}{\eV} MAE.
The FC NO MAE presented in Table~\ref{tab:tab5} is computed with only 6 out of 8 systems as the FC NO approximation led to qualitatively wrong band gaps for \ce{BN} and \ce{GaN}.
This can be overcome by modifying the procedure of Sec.~\ref{sec:theoretical_background} such that only the virtual-virtual block of the one-body density matrix is diagonalized and used to rotate the virtual orbitals to the NO basis while the occupied orbitals remain in the MO basis.
The results for this set of orbitals are referred to as frozen virtual natural orbitals (FVNO) and Table~\ref{tab:tab5} shows that, as expected, this leads to similar FC errors as in MO.

The error due to the truncation of high-lying orbitals is assessed in the VNO basis, see Table~\ref{tab:tab5}, as in the end it should be combined with the FC approximation.
As expected from the example of bulk silicon, the savings due to the FVNO approximation are more modest in this case than for molecules.
A MAE of \SI{0.05}{\eV} is obtained by truncating, on average, only 18\% of the virtual orbital space.
As seen in Table~\ref{tab:tab2}, the FVO approximation becomes more efficient in larger bases.
However, it is not possible for the usual Gaussian orbital basis sets in solids as they lead to large linear dependencies.
Therefore, the FVO machinery will become more interesting when combined with the new generation of basis sets for solids currently being developed.~\cite{DagCivMas_2020,ZhoGulZgi_2021,YeBer_2022,YuZhaZha_2026}
The NAF results displayed in Table~\ref{tab:tab5} show that the NAF criterion of \num{1e-3} leads to a MAE of \SI{0.03}{\eV} with almost half of the auxiliary basis functions removed on average.
The less conservative \num{5e-3} criterion discards 70\% of the auxiliary set on average and is associated with a MAE of \SI{0.05}{\eV}.

Finally, we assess the error of the combination of the three approximations.
Based on the previous observations, this is done in VNO orbitals, the FC approximation uses small cores for \ce{Li} and \ce{Mg} while the FVNO and NAF truncations are done according to the criteria of 99.5\% and \num{1e-3}, respectively.
This leads to a MAE of \SI{0.05}{\eV}, which can be considered acceptable for periodic systems and which is smaller than the intrinsic $GW$ error (usually around 0.2--\SI{0.3}{\eV}).

%=================================================================%
\section{Conclusion}
\label{sec:conclusion}
%=================================================================%

In this work, we have assessed the error in sc$GW$ IPs and EAs of molecules, as well as band gaps of periodic solids, due to three different approximations based on orbital space and auxiliary basis truncation.
These truncations lower the computational cost of each sc$GW$ iteration and hence make it possible to extend the domain of applicability of sc$GW$ to larger systems.
The benchmark studies performed in this manuscript are employed to define default thresholds which are associated with acceptable errors, defined as \SI{1}{kcal/mol}$\approx$\SI{0.043}{\eV} throughout this manuscript.

The FC approximation introduces errors of about \SI{0.01}{\eV} for molecular IPs and EAs when applied in the MO or NO basis.
For solids it is less accurate, with a MAE of \SI{0.05}{\eV} on band gaps in the MO basis, slightly above our threshold.
However, errors comparable to those observed for molecules can be obtained if a smaller core is used for elements of the first two columns.
For FNO truncation, NOs obtained from $G_0W_0$@HF and truncated at 99\% of the cumulative virtual occupation are sufficient to preserve chemical accuracy for IPs.
On the other hand, the description of EAs and band gaps requires a more conservative 99.5\%.
The FNO truncation yields larger savings in larger basis sets but, unfortunately, this cannot yet be exploited for solids, because current large basis sets suffer from linear dependencies when applied to solids.~\cite{DagCivMas_2020,ZhoGulZgi_2021,YeBer_2022,YuZhaZha_2026}
For the auxiliary basis truncation, a NAF threshold of \num{1e-3} is transferable across basis sets, systems (molecules and solids) and properties (IPs and EAs) and typically removes 40--50\% of the auxiliary functions.
Combining these three approximations yields speedups of 4$\times$ to 26$\times$ depending on the system, with the greatest gains achieved in larger basis sets.
These speedups will enable sc$GW$ simulations for larger systems across both quantum chemistry and condensed matter.

A natural extension of this work is to apply these approximations to self-energies going beyond $GW$, e.g., in vertex corrections.~\cite{MonHolKlo_2023}
These methods are costlier than $GW$, so the computational savings could become even more important.
In this work, $G_0W_0$ was used as the lower-level method to obtain correlated orbitals and sc$GW$ as the higher-level method whose cost should be mitigated.
In the case of vertex corrections, one could use $G_0W_0$ or sc$GW$ as the lower-level method and similarly the target method could be either one-shot or fully self-consistent calculations involving vertex corrections.

Finally, relativistic effects are usually encoded in the pseudo-potential description of the core electrons.
However, the design of pseudo-potentials that accurately describe these effects remains a challenging task.~\cite{ZhoKinWan_2024}
Therefore, \textit{ab initio} all-electron relativistic methods are highly desirable but because they require spinors instead of spatial orbitals their computational cost is also intrinsically higher than that of their non-relativistic counterparts.
The FNO approximation has already been shown to be useful for relativistic CC and ADC calculations.~\cite{YuaVisGom_2022,ChaMajDut_2026,ManDut_2026}
We plan to investigate the frozen natural spinor approximation, as well as FC and NAF, within the X2C1e sc$GW$ framework in the near future.~\cite{YehSheSun_2022,AbrHarZgi_2024,HarAbrZgi_2024,AdaAbrZgi_2026}

%--------------------------%
\acknowledgements{
 A. M. and D. Z. were supported from the National Science Center of Poland grant: Opus 27 ``Ab-initio Green’s function methods for modeling magnetic compounds with strong spin orbit coupling'', DEC-2024/53/B/ST4/02791.
 M. W. was supported from the Winter Fellowship for graduate student at the Chemistry Department, University of Michigan.
 G. H. was supported from the National Science Foundation under Grant No. OAC-2310582.
}
%--------------------------%

%--------------------------%
\section*{Data availability statement}
%--------------------------%

The data that support the findings of this study are available within the article and its supplementary material.

%--------------------------%
\bibliography{biblio}
%--------------------------%

\end{document}